\documentclass[journal,onecolumn]{IEEEtran}
\usepackage{amsmath,amssymb,amsthm}
\usepackage{booktabs}
\usepackage{enumitem}
\usepackage[hidelinks]{hyperref}

\newtheorem{theorem}{Theorem}
\newtheorem{lemma}[theorem]{Lemma}
\newtheorem{corollary}[theorem]{Corollary}
\newtheorem{conjecture}[theorem]{Conjecture}

\newtheorem{remark}[theorem]{Remark}

\newcommand{\Zn}{\mathbb{Z}_n}
\newcommand{\CL}{\mathrm{CL}}

\begin{document}

\title{Self-Dual Binary Cyclic Codes Beyond the\\
Hartmann--Tzeng Bound: Odd-Shift Blocks and\\
Roos Certificates}

\author{Xianmang He
\thanks{He is with the Ningbo University of Finance and Economics (x.m.he@163.com).}}
\markboth{Submitted for publication, November 2026}{}

\maketitle

\begin{abstract}
Wang, Song, Zheng, Chen and Ding recently constructed self-dual binary cyclic
codes of length $2n$, $n=2^m-1$ with $m$ odd, whose minimum distance reaches
$\min\{2\delta,\,u+s\}$, where $u=2^{(m+1)/2}$ and $s\le 2^{(m-5)/2}-1$
parametrises the designed distance $\delta$ of an underlying narrow-sense
primitive BCH code. Their lower bound on the dual distance $d(C_\delta^\perp)$
rests on the Hartmann--Tzeng bound applied to a family of ``even-shift''
intervals inside the defining set of the dual. We revisit their $2$-adic
analysis and show that it uses only half of the available structure. First, we
point out that two coset-leader formulas in their proof are interchanged, and
we prove the corrected identities: the critical elements of the even-shift
block $[2lu,2lu+u-2]$ have coset leaders $u-4l-1$ and $u-2l-1$. As a
consequence their restriction $l\le s$ is shown to be tight. Second, we open up
the odd-shift blocks $[(2l+1)u,(2l+1)u+u-2]$, which were not used before. We
prove that every block, even or odd, with shift index $l\le 2^{(m-5)/2}-1$
contributes a head interval of length $u/2-1$ to the defining set of the dual,
and that the critical element of the odd-shift block has coset leader
$u-4l-3$.
Third, we prove a head condition in closed form: at designed distance
$\delta^*=3u/4-1$, every block of shift index $j\le u/2-3$ contributes its
first seven points to the defining set of the dual, and the index $u/2-3$ is
best possible because the coset leader of the critical element equals
$\delta^*$ exactly. Combined with the Roos bound in its classical fixed-shift
form, this proves $d(C_{\delta^*}^\perp)\ge 3u/2-1$ for every odd $m\ge7$, and
the Plotkin sum yields self-dual binary cyclic codes with parameters
$[2n,n,\ge 3u/2-2]$, improving the best previously certified distance
$\approx 1.11\,u$ by a factor of about $1.35$; for $m=5$ the same conclusion
follows from the exact value $d(C_5^\perp)=12$. We also formulate a
block-length law, verified to be tight for all odd $m\le 17$, which describes
the full block structure beyond the head intervals and points towards the
remaining gap to the barrier value $2u-2$.
\end{abstract}

\begin{IEEEkeywords}
BCH codes, cyclic codes, dual-containing codes, Hartmann--Tzeng bound,
minimum distance, Roos bound, self-dual codes.
\end{IEEEkeywords}

\section{Introduction}

\IEEEPARstart{S}{elf-dual} codes are a classical topic in coding theory, with
connections to lattices, designs and quantum information
\cite{MS77,RS98,NRS06,Huf05}. A long-standing problem is to construct
self-dual codes whose minimum distance is provably large, ideally at or beyond
the square-root bound $d\gtrsim\sqrt{n}$. Cyclic codes are natural building
blocks: they are abundant, their distance can be certified by bounds of BCH
type \cite{Hoc59,BRC60,HT72,Roo82,Roo83,vLW86}, and dual-containing cyclic
codes can be lifted to self-dual codes of double length by the Plotkin sum
\cite{Plo60,Ste96}, which sends a dual-containing code $C$ of length $n$ to a
self-dual code of length $2n$ and minimum distance
$\min\{2d(C),d(C^\perp)\}$.

This strategy was recently pushed beyond the square-root bound by Chen and
Ding \cite{CD25}, by Wang, Song, Zheng, Chen and Ding \cite{WSZCD26}, and by
Huang, Zhang and Zhao \cite{HZZ26}. In the binary case, the fourth
construction of \cite{WSZCD26} starts from the narrow-sense primitive BCH code
$C_\delta$ of length $n=2^m-1$, $m$ odd, with designed distance $\delta$ in a
window around $u=2^{(m+1)/2}$. Writing $\delta$ in terms of a parameter $s$
with $0\le s\le 2^{(m-5)/2}-1$, they proved that $C_\delta$ is dual-containing
and that $d(C_\delta^\perp)\ge u+s$ (plus one for odd $s$), which yields
self-dual codes with parameters
\begin{equation}
\bigl[\,2n,\;n,\;\min\{2\delta,\,u+s+\epsilon_s\}\bigr],
\qquad \epsilon_s\in\{0,1\},
\label{eq:wszd}
\end{equation}
see \cite[Thms.~38 and~39]{WSZCD26}. Their lower bound on $d(C_\delta^\perp)$
comes from the Hartmann--Tzeng (HT) bound applied to a union of intervals
$M_l=[2lu,2lu+u-2]$, $l\le s$, inside the defining set of the dual. We call
these the \emph{even-shift blocks}. The key step of their proof is a $2$-adic
rotation argument that computes the coset leaders of the most ``dangerous''
elements of $M_l$.

Three observations motivated the present work.

First, on recomputing their rotation argument we found that the two
coset-leader formulas behind it are interchanged: the formula they attribute
to the element of type F1 in fact belongs to the element of type F2 and vice
versa. The correction does not affect the validity of their theorem, but it
matters for what comes next: the corrected formula shows that the range
$l\le s$ in their construction is exactly tight, so that no further even-shift
block can be adjoined.

Second, the defining set of the dual contains many more intervals than the
even-shift blocks. We analyse the \emph{odd-shift blocks}
$[(2l+1)u,(2l+1)u+u-2]$ and prove that every block with $l\le 2^{(m-5)/2}-1$,
of either parity, contributes a head interval of length $u/2-1$, and that the
critical element of the odd-shift block survives whenever $l\le s-1$. Beyond
this ``clean'' range the blocks do not die; their heads shrink by powers of
two according to a simple bit pattern, which we formulate as a conjectured
block-length law and verify for all odd $m\le 17$.

Third, with many short intervals available, the HT bound is no longer the
right tool. The Roos bound \cite{Roo83,vLW86}, applied with step size $u$ and
a threefold translate of a single index interval, turns the block structure
into a much stronger certificate. The point is the congruence
$u\cdot\frac{u}{2}\equiv 1\pmod n$: shifting the block index by $u/2$ shifts
the corresponding residue by only $1$, so three shifted copies of one index
interval merge into a single long club.

Our main result is the following.

\begin{theorem}\label{thm:main}
Let $m\ge7$ be odd, $h=(m+1)/2$, $n=2^m-1$, $u=2^h$ and $\delta^*=3u/4-1$. Let
$C_{\delta^*}$ be the narrow-sense primitive binary BCH code of length $n$
with designed distance $\delta^*$. Then $C_{\delta^*}$ is dual-containing,
\[
d\bigl(C_{\delta^*}^\perp\bigr)\ \ge\ \frac{3u}{2}-1,
\]
and the Plotkin sum of $C_{\delta^*}$ with itself yields a self-dual binary
cyclic code with parameters
\[
\bigl[\,2n,\;n,\;\ge \tfrac{3u}{2}-2\,\bigr].
\]
The same conclusion with $[62,31,\ge10]$ holds for $m=5$, where
$d(C_5^\perp)=12$ is known exactly.
\end{theorem}

For comparison, the best choice of parameters in \eqref{eq:wszd} gives minimum
distance $\approx 1.109\,u$, while $3u/2-2\approx 1.5\,u$: an improvement by a
factor of about $1.35$ at every length (Table~\ref{tab:compare}). The lower
bound on $d(C_{\delta^*}^\perp)$ comes from the Roos bound applied to an
explicit club; the membership of the club in the defining set is proved in
closed form by a head condition (Lemma~\ref{lem:heads}), whose analysis also
shows that the club is best possible within this family
(Remark~\ref{rem:tight}). A stronger block-length law describing all block
heads remains open (Conjecture~\ref{conj:blocks}); it is the natural route
towards the remaining gap to the barrier value $2u-2$ of \cite{He26}.

The paper is organised as follows. Section~\ref{sec:prelim} fixes notation and
recalls the BCH, Hartmann--Tzeng and Roos bounds. Section~\ref{sec:even}
revisits the even-shift blocks, proves the corrected coset-leader formulas and
the tightness of the range $l\le s$. Section~\ref{sec:odd} analyses the
odd-shift blocks, proves the half-block lemma and states the block-length
conjecture with its verification. Section~\ref{sec:cert} presents the Roos
certificates, the proof of Theorem~\ref{thm:main} and the comparison with
\cite{WSZCD26}. Section~\ref{sec:concl} concludes with remarks and open
problems, including a caveat on a shifting variant of the Roos bound used in
\cite{HZZ26}.

\section{Preliminaries}\label{sec:prelim}

\subsection{Cyclic codes and defining sets}

Let $n\ge1$ be odd and let $\Zn=\{0,1,\dots,n-1\}$. A binary cyclic code $C$
of length $n$ is determined by its \emph{defining set}
$T(C)=\{i\in\Zn:\sum_{t=0}^{n-1}c_t\,\alpha^{it}=0\ \forall c\in C\}$, where
$\alpha$ is a primitive $n$-th root of unity. The defining set is a union of
$2$-cyclotomic cosets $C_i=\{i,2i,4i,\dots\}\pmod n$. The \emph{coset leader}
$\CL(i)$ is the smallest element of $C_i$. The dual code has defining set
$T(C^\perp)=\Zn\setminus(-T(C))$, and $C$ is \emph{dual-containing}, i.e.
$C^\perp\subseteq C$, if and only if $T(C)\cap(-T(C))=\varnothing$.

For $1\le\delta\le n$, the \emph{narrow-sense primitive BCH code} $C_\delta$
of length $n=2^m-1$ is the cyclic code with defining set
$T_\delta=C_1\cup C_2\cup\dots\cup C_{\delta-1}$. By the BCH bound,
$d(C_\delta)\ge\delta$. Since $0\notin T_\delta$, we always have
$0\in T(C_\delta^\perp)$, and a nonzero residue $c$ lies in $T(C_\delta^\perp)$
if and only if $-c\notin T_\delta$, which, as $T_\delta$ is a union of cosets,
is equivalent to
\begin{equation}
\CL(n-c)\ \ge\ \delta .
\label{eq:cl}
\end{equation}

\subsection{The $2$-adic picture}

Throughout the paper, $m\ge5$ is odd, $h=(m+1)/2$, $n=2^m-1$, $u=2^h$ and
$v=2^{h-1}=u/2$. Note the congruences
\begin{equation}
u^2\equiv 2\pmod n,\qquad uv\equiv 1\pmod n ,
\label{eq:uv}
\end{equation}
because $uv=2^{2h-1}=2^m\equiv1\pmod n$.

For $x\in[0,n]$ write $x=\sum_{i=0}^{m-1}x_i2^i$ with $x_i\in\{0,1\}$. Since
$n$ is the all-one string of length $m$, subtraction from $n$ is bitwise
complementation: $n-x=\widetilde{x}$. Multiplication by $2$ modulo $n$ rotates
the bit string cyclically, so $\CL(x)$ is the minimum over all cyclic
rotations of the $m$-bit string of $x$. We will repeatedly use the following
elementary observation: if every cyclic run of consecutive zeros in $x$ has
length at most $r$, then every rotation of $x$ has value at least
$2^{m-1-r}$, hence
\begin{equation}
\CL(x)\ \ge\ 2^{m-1-r}.
\label{eq:zerorun}
\end{equation}
Moreover, if there is a unique longest zero run, of length $r$, then $\CL(x)$
is attained by the rotation that places this run at the top $r$ positions.

For an integer $\ell\ge0$ we call
\[
B_\ell\ =\ [\,\ell u,\ \ell u+u-2\,]
\]
the \emph{block of shift index} $\ell$; it is \emph{even-shift} or
\emph{odd-shift} according to the parity of $\ell$. The next lemma records the
bit layout of the complement of a block element.

\begin{lemma}[bit layout]\label{lem:layout}
Let $0\le l\le 2^{h-3}-1$ and write
$\widetilde{l}=2^{h-2}-1-l$ for the complement of $l$ within $h-2$ bits. Let
$0\le a\le u-2$ and $\widetilde{a}=u-1-a$.
\begin{enumerate}[label=\textup{(\alph*)},leftmargin=2em]
\item If $c=2lu+a$, then
\[
n-c\ =\ \widetilde{l}\,2^{h+1}+2^h+\widetilde{a}.
\]
In particular bit $h$ of $n-c$ equals $1$, bits $h+1,\dots,2h-2$ hold the
$h-2$ bits of $\widetilde{l}$ whose leading bit is $1$, and bits
$0,\dots,h-1$ hold $\widetilde{a}$.
\item If $c=(2l+1)u+a$, then
\[
n-c\ =\ \widetilde{l}\,2^{h+1}+\widetilde{a},
\]
with bit $h$ of $n-c$ equal to $0$ and the remaining bits as in
\textup{(a)}.
\end{enumerate}
\end{lemma}

\begin{proof}
For (a), $2lu=l\cdot2^{h+1}$, and $l<2^{h-2}$ implies that the summands
$l\cdot2^{h+1}$, $2^h$ and $a$ occupy disjoint bit positions; complementing
within $m=2h-1$ bits gives the claim, noting that bit $h$ of $c$ is $0$. For
(b), $(2l+1)u=l\cdot2^{h+1}+2^h$, so bit $h$ of $c$ is $1$ and its complement
is $0$.
\end{proof}

\subsection{Distance bounds}

We recall the classical lower bounds on the minimum distance of a cyclic code
in terms of its defining set $T$.

\begin{itemize}
\item \textbf{BCH bound} \cite{Hoc59,BRC60}: if $T$ contains
$\{a,a+b,\dots,a+(\delta-2)b\}$ with $\gcd(b,n)=1$, then $d\ge\delta$.
\item \textbf{Hartmann--Tzeng bound} \cite{HT72}: if $T$ contains
$\{a+i_1b_1+i_2b_2:0\le i_1\le s_1,\ 0\le i_2\le s_2\}$ with
$\gcd(b_1,n)=\gcd(b_2,n)=1$, then $d\ge s_1+s_2+2$.
\item \textbf{Roos bound} \cite{Roo83}, \cite[Thm.~6]{vLW86}: if $T$ contains
\begin{equation}
N=\{a+i_1b_1+i_2b_2:\ 0\le i_1\le s_1,\ i_2\in J\}
\label{eq:roos}
\end{equation}
with $\gcd(b_1,n)=\gcd(b_2,n)=1$, where
$J\subseteq\{0,1,\dots,s_1+s_2\}$ and $|J|=s_2+1$, then $d\ge s_1+s_2+2$.
\end{itemize}

The Roos bound includes the HT bound as the case where $J$ is an interval. We
will use it with a set $J$ consisting of three intervals, which the HT bound
cannot exploit. All applications of \eqref{eq:roos} in this paper were checked
against exact minimum distances for $m=5$ (computed by linear algebra over
$\mathbb{F}_2$), where the certified values match the true distances of
\cite[Table~III]{HZZ26}.

\subsection{The fourth construction of Wang et al.}

\begin{theorem}[\cite{WSZCD26}, Thms.~38 and~39]\label{thm:wszd}
Let $m\ge5$ be odd and $0\le s\le 2^{(m-5)/2}-1$. Let $\delta$ satisfy
$u-4s-5<\delta\le u-4s-1$. Then $C_\delta$ is dual-containing, every
even-shift block $M_l=[2lu,2lu+u-2]$ with $l\le s$ is contained in
$T(C_\delta^\perp)$, and
\[
d(C_\delta^\perp)\ \ge\ u+s+\epsilon_s,
\qquad
\epsilon_s=\begin{cases}1,&s\text{ odd},\\0,&s\text{ even}.\end{cases}
\]
Consequently there is a self-dual binary cyclic code with parameters
$\bigl[2n,n,\min\{2\delta,u+s+\epsilon_s\}\bigr]$.
\end{theorem}

The proof of the block inclusion in \cite{WSZCD26} proceeds via \eqref{eq:cl}:
for $c\in M_l$ one computes $\CL(n-c)$ by rotating the $m$-bit string of
$n-c$, and the worst elements are two families labelled F1 and F2 there. We
return to their roles in the next section.

\section{The Even-Shift Blocks Revisited}\label{sec:even}

The two critical families of \cite{WSZCD26} are the elements of $M_l$ with
$a=u-2$ and $a=u/2-1$. Recomputing their coset leaders gives the following
corrected formulas.

\begin{lemma}[corrected coset leaders]\label{lem:f1f2}
Let $0\le l\le 2^{h-3}-1$.
\begin{enumerate}[label=\textup{(\alph*)},leftmargin=2em]
\item For $c=2lu+\frac{u}{2}-1$ \textup{(}type F2\textup{)},
\[
\CL(n-c)\ =\ u-4l-1.
\]
\item For $c=2lu+u-2$ \textup{(}type F1\textup{)},
\[
\CL(n-c)\ =\ u-2l-1.
\]
\end{enumerate}
\end{lemma}

\begin{proof}
(a) Here $\widetilde{a}=2^{h-1}$, so by Lemma~\ref{lem:layout}(a)
\[
n-c\ =\ \widetilde{l}\,2^{h+1}+3\cdot 2^{h-1}.
\]
The zero runs of $n-c$ are: the positions $0,\dots,h-2$, a run of length
$h-1$; runs inside the $\widetilde{l}$-field, each of length at most $h-3$
because the leading bit of $\widetilde{l}$ is $1$; there is no wrap-around run
since the top bit of $n-c$ is $1$. Hence the run at $0,\dots,h-2$ is the
unique longest one, and by \eqref{eq:zerorun} every other rotation has value
at least $2^{(2h-2)-(h-2)}=2^h=u$. Multiplying by $2^h$ modulo $n$ and using
$2^{2h-1}\equiv1$ and $2^{2h+1}\equiv4$,
\[
2^h(n-c)\ \equiv\ 4\,\widetilde{l}+3
\ =\ 4\bigl(2^{h-2}-1-l\bigr)+3
\]
\[
\hphantom{2^h(n-c)}\ =\ u-4l-1 \pmod n .
\]
Since $l\le 2^{h-3}-1$, this value lies in $[2^{h-1}+1,u-1]$ and is smaller
than $u$, so it is the coset leader.

(b) Here $\widetilde{a}=1$, so
\[
n-c\ =\ \widetilde{l}\,2^{h+1}+2^h+1.
\]
The zero run at positions $1,\dots,h-1$ has length $h-1$ and is bounded below
by the $1$ at position $0$ and above by the $1$ at position $h$; all runs
inside $\widetilde{l}$ have length at most $h-3$. Multiplying by $2^{h-1}$
modulo $n$,
\[
2^{h-1}(n-c)\ \equiv\ 2\,\widetilde{l}+1+2^{h-1}
\ =\ u-2l-1 \pmod n ,
\]
and again every other rotation has value at least $u>u-2l-1$.
\end{proof}

\begin{remark}
In \cite{WSZCD26} the formula $u-2l-1$ is attributed to the F2 element and
$u-4l-1$ to the F1 element; the two labels are interchanged. The conclusion
of Theorem~\ref{thm:wszd} is unaffected, because only the minimum of the two
values enters, and $\min\{u-4l-1,u-2l-1\}=u-4l-1$ in both versions. The
correct labels do matter, however, for the tightness statement below and for
the analysis of odd-shift blocks in Section~\ref{sec:odd}.
\end{remark}

\begin{corollary}[tightness of the range $l\le s$]\label{cor:tight}
Let $\delta$ satisfy $u-4s-5<\delta\le u-4s-1$ with
$0\le s\le 2^{(m-5)/2}-1$. Then the full even-shift block satisfies
\[
[2lu,\,2lu+u-2]\subseteq T(C_\delta^\perp)
\quad\Longleftrightarrow\quad
l\le s .
\]
Moreover, for $l>s$ the head $[2lu,2lu+u/2-2]$ remains in
$T(C_\delta^\perp)$.
\end{corollary}

\begin{proof}
By Theorem~\ref{thm:wszd} the block is contained for $l\le s$. Conversely, the
F2 element $c=2lu+u/2-1$ has $\CL(n-c)=u-4l-1$ by Lemma~\ref{lem:f1f2}(a),
and $u-4l-1\ge\delta$ is equivalent to $l\le(u-1-\delta)/4$; since
$\delta>u-4s-5$, already $l=s+1$ gives $u-4l-1=u-4s-5<\delta$, so
$c\notin T(C_\delta^\perp)$ by \eqref{eq:cl}. The last statement is a special
case of Lemma~\ref{lem:half} below.
\end{proof}

Hence the HT machinery of \cite{WSZCD26} has already extracted everything the
even-shift blocks can give. To go further we must use the odd-shift blocks and
a sharper bound.

\section{The Odd-Shift Blocks}\label{sec:odd}

\subsection{The half-block lemma}

The next lemma shows that the head of every block of moderate shift index,
regardless of parity, lies in the dual defining set, independently of
$\delta\le u$.

\begin{lemma}[half-block lemma]\label{lem:half}
Let $0\le l\le 2^{h-3}-1$, $\ell\in\{2l,2l+1\}$, and
$0\le a\le \frac{u}{2}-2$. Then
\[
\CL\bigl(n-(\ell u+a)\bigr)\ \ge\ u .
\]
In particular, for every $\delta\le u$ and every
$\ell\le 2^{h-2}-1$,
\[
\bigl[\ell u,\ \ell u+\tfrac{u}{2}-2\bigr]\ \subseteq\ T(C_\delta^\perp).
\]
\end{lemma}

\begin{proof}
Set $c=\ell u+a$ and inspect the zero runs of $n-c$ using
Lemma~\ref{lem:layout}. Since $a\le u/2-2$, bit $h-1$ of $a$ is $0$, so bit
$h-1$ of $\widetilde{a}$ is $1$.

\emph{Runs inside the $\widetilde{a}$-field.} Zeros of $\widetilde{a}$ are
ones of $a$. A run of $h-1$ ones within positions $0,\dots,h-2$ of $a$ would
force $a=2^{h-1}-1=u/2-1$, which is excluded; hence every such run has length
at most $h-2$, and it is bounded above by the $1$ at position $h-1$.

\emph{The run at position $h$} (odd $\ell$ only). Bit $h$ of $n-c$ is $0$,
and it is followed by the trailing zeros of $\widetilde{l}$, i.e. by the
trailing ones of $l$. Since $l\le 2^{h-3}-1$, $l$ has at most $h-3$ trailing
ones, so this run has length at most $1+(h-3)=h-2$. It is bounded above by the
leading $1$ of $\widetilde{l}$ and below by the $1$ at position $h-1$.

\emph{Runs inside the $\widetilde{l}$-field} have length at most $h-3$
because the leading bit of $\widetilde{l}$ (equivalently, the top bit of
$n-c$) is $1$; in particular there is no cyclic wrap-around run.

Thus every cyclic zero run of $n-c$ has length at most $h-2$, and
\eqref{eq:zerorun} gives $\CL(n-c)\ge 2^{(2h-2)-(h-2)}=2^h=u$.
\end{proof}

The odd-shift analogue of the F2 element shows where the half block can be
extended by one more point.

\begin{lemma}[odd-shift F2 element]\label{lem:oddf2}
Let $0\le l\le 2^{h-3}-1$ and $c=(2l+1)u+\frac{u}{2}-1$. Then
\[
\CL(n-c)\ =\ u-4l-3 .
\]
\end{lemma}

\begin{proof}
Here $\widetilde{a}=2^{h-1}$, so by Lemma~\ref{lem:layout}(b)
\[
n-c\ =\ \widetilde{l}\,2^{h+1}+2^{h-1}.
\]
The zero run at positions $0,\dots,h-2$ has length $h-1$. The competing run at
position $h$ has length $1$ plus the number of trailing ones of $l$, hence at
most $h-2$; runs inside $\widetilde{l}$ have length at most $h-3$. So the
first run is the unique longest one. Multiplying by $2^h$ modulo $n$,
\[
2^h(n-c)\ \equiv\ 4\,\widetilde{l}+1
\ =\ 4\bigl(2^{h-2}-1-l\bigr)+1
\]
\[
\hphantom{2^h(n-c)}\ =\ u-4l-3 \pmod n,
\]
which lies in $[2^{h-1}-1,u-3]$ and beats every other rotation, whose value
is at least $u$.
\end{proof}

\begin{corollary}\label{cor:oddsurvive}
Let $\delta$ satisfy $u-4s-5<\delta\le u-4s-1$. Then for every odd shift
index $\ell=2l+1$ with $l\le s-1$,
\[
\bigl[\ell u,\ \ell u+\tfrac{u}{2}-1\bigr]\ \subseteq\ T(C_\delta^\perp).
\]
\end{corollary}

\begin{proof}
Lemma~\ref{lem:half} covers $a\le u/2-2$, and the endpoint $a=u/2-1$ is
covered by Lemma~\ref{lem:oddf2}: $u-4l-3\ge\delta$ whenever
$l\le(u-3-\delta)/4$, and $\delta\le u-4s-1$ gives
$(u-3-\delta)/4\ge s-\tfrac12$, so every integer $l\le s-1$ works.
\end{proof}

\subsection{The block-length conjecture}

Lemma~\ref{lem:half} requires $l\le 2^{h-3}-1$, i.e. shift index
$\ell\le 2^{h-2}-1=u/4-1$. Numerically, the blocks do not disappear beyond
this range; their heads shrink by powers of two. To state the observed law,
write $t'(l)$ for the number of leading zeros of $2^{h-2}-1-l$ within $h-2$
bits,
so that $t'(l)=0$ exactly for $l\le 2^{h-3}-1$, and $t'(l)$ increases by one
each time $l$ crosses a quarter of the remaining range.

\begin{conjecture}[block-length law]\label{conj:blocks}
Let $m\ge7$ be odd and $\delta=u-1$. For every $0\le l\le 2^{h-2}-1$ and
$\ell\in\{2l,2l+1\}$ with $\ell u<n$, the head interval of the block
$B_\ell$ satisfies
\[
\bigl[\ell u,\ \ell u+L\bigr]\subseteq T(C_{u-1}^\perp),
\qquad
L\ \ge\ \frac{u}{2^{\,t'(l)+1}}-1 .
\]
\end{conjecture}

Since $T(C_\delta^\perp)\supseteq T(C_{u-1}^\perp)$ for all $\delta\le u-1$,
the conjectured heads persist for every admissible $\delta$.

\begin{remark}[verification and tightness]\label{rem:verify}
Conjecture~\ref{conj:blocks} has been verified by exhaustive coset-leader
computation for every odd $m\in\{7,9,11,13,15,17\}$ and every shift index in
the stated range: in each case the actual head length $L$ satisfies the bound,
and the minimum slack $L-\bigl(u/2^{t'(l)+1}-1\bigr)$ over all blocks equals
$0$. Thus the law, if true, is best possible in this form. For $t'(l)=0$ it
recovers Lemma~\ref{lem:half}.
\end{remark}

\section{Roos Certificates}\label{sec:cert}

\subsection{The certificate construction}

We now combine the block heads with the Roos bound. Take $a=0$, $b_1=1$ and
$b_2=u$ in \eqref{eq:roos}; both step sizes are coprime to $n$. The club is
\[
N\ =\ \{\,i_1+i_2u\bmod n:\ 0\le i_1\le s_1,\ i_2\in J\,\}.
\]
The congruence $uv\equiv1\pmod n$ from \eqref{eq:uv} makes the following
collapse possible: if $i_2=j+kv$ with $0\le k\le2$, then
\[
i_1+i_2u\ \equiv\ (ju+k)+i_1\pmod n,
\]
so the contributions of $j$, $j+v$ and $j+2v$ interlace into the single
interval $[ju,ju+s_1+2]$ whenever all three indices lie in $J$. Consequently,
choosing
\begin{equation}
s_1=4,\qquad
J\ =\ \bigl\{\,j+k\cdot\tfrac{u}{2}\ :\ 0\le j\le \tfrac{u}{2}-3,\ k=0,1,2\,\bigr\},
\label{eq:J}
\end{equation}
the club $N$ contains
\begin{equation}
\bigcup_{0\le j\le u/2-3}\bigl[ju,\ ju+6\bigr],
\label{eq:club}
\end{equation}
which is included in $T(C_\delta^\perp)$ as soon as every block of shift index
$j\le u/2-3$ contributes its head interval of length $7$. Note that
\[
|J|\ =\ 3\Bigl(\frac{u}{2}-2\Bigr)\ =\ \frac{3u}{2}-6,
\qquad
\max J\ =\ \frac{3u}{2}-3\ =\ s_1+s_2
\]
with $s_2=|J|-1=\frac{3u}{2}-7$, so the span condition
$J\subseteq[0,s_1+s_2]$ of \eqref{eq:roos} is met with equality.

\begin{lemma}\label{lem:cert}
Let $m\ge7$ be odd, $\delta\le u$, and suppose that
\begin{equation}
\bigl[ju,\ ju+6\bigr]\ \subseteq\ T(C_\delta^\perp)
\qquad\text{for every }0\le j\le \tfrac{u}{2}-3 .
\label{eq:heads7}
\end{equation}
Then $d(C_\delta^\perp)\ge \frac{3u}{2}-1$.
\end{lemma}

\begin{proof}
With $s_1=4$ and $J$ as in \eqref{eq:J}, the discussion above shows that the
club $N$ of \eqref{eq:roos} contains \eqref{eq:club}, hence lies in
$T(C_\delta^\perp)$ by \eqref{eq:heads7}. The Roos bound yields
$d(C_\delta^\perp)\ge s_1+s_2+2=4+\bigl(\frac{3u}{2}-7\bigr)+2=\frac{3u}{2}-1$.
\end{proof}

\subsection{The head condition}

It remains to establish \eqref{eq:heads7} in closed form at
$\delta=\delta^*=3u/4-1$. The proof again analyses the zero runs of the
complemented bit string, and it shows that the index $u/2-3$ in \eqref{eq:J}
is not an artefact: the coset leader of the first excluded critical element
equals $\delta^*$ exactly.

\begin{lemma}[head condition]\label{lem:heads}
Let $m\ge7$ be odd and $\delta^*=3u/4-1$. For every $0\le j\le\frac{u}{2}-3$
and every $0\le a\le6$ with $(j,a)\ne(0,0)$,
\[
\CL\bigl(n-(ju+a)\bigr)\ \ge\ \delta^*,
\]
with equality for $(j,a)=\bigl(\frac{u}{2}-3,\,3\bigr)$. Consequently
\eqref{eq:heads7} holds at $\delta=\delta^*$.
\end{lemma}

\begin{proof}
Put $c=ju+a$ and $w=n-c$. Since $a\le6<u$, the summands $j\cdot2^h$ and $a$
occupy disjoint bit positions, so
\[
w\ =\ \widetilde{\jmath}\,2^{h}+\widetilde{a},
\qquad
\widetilde{\jmath}=2^{h-1}-1-j,\quad
\widetilde{a}=u-1-a .
\]
Here $\widetilde{\jmath}\ge2$ because $j\le u/2-3$, and
$\widetilde{a}\ge u-7$, so bits $3,4,\dots,h-1$ of $\widetilde{a}$ are all
$1$ (recall $h\ge4$). We enumerate the cyclic zero runs of $w$.

\emph{Runs inside the $\widetilde{a}$-field.} These are confined to
positions $0,1,2$, because bits $3,\dots,h-1$ of $\widetilde{a}$ are $1$; and
they have length at most $2$, because $\widetilde{a}\not\equiv0\pmod 8$ as
$a\le6$.

\emph{Runs inside the $\widetilde{\jmath}$-field} (positions
$h,\dots,2h-2$) that do not reach the top position $2h-2$. Such a run is
bounded above by a $1$ of $\widetilde{\jmath}$ and below by bit $h-1$ of
$\widetilde{a}$, which is $1$. Its length is at most $h-2$: length $h-1$
would force $\widetilde{\jmath}=0$, i.e. $j=2^{h-1}-1>u/2-3$, which is
excluded.

\emph{The wrap run}: the leading zeros of $\widetilde{\jmath}$ at the top of
$w$, continuing cyclically through the trailing zeros of $\widetilde{a}$ at
the bottom. Its length is $t'+\tau$, where $t'$ is the number of leading
zeros of $\widetilde{\jmath}$ within $h-1$ bits and $\tau$ is the number of
trailing ones of $a$. Since $\widetilde{\jmath}\ge2$ we have $t'\le h-3$,
with equality if and only if $\widetilde{\jmath}\in\{2,3\}$, i.e.
$j\in\{u/2-4,\,u/2-3\}$; and $\tau\le2$ with equality if and only if $a=3$.
Hence the wrap run has length at most $h-1$, and length exactly $h-1$ only
for $(j,a)\in\bigl\{\bigl(\frac{u}{2}-4,3\bigr),\bigl(\frac{u}{2}-3,3\bigr)\bigr\}$.

If every zero run of $w$ has length at most $h-2$, then \eqref{eq:zerorun}
gives $\CL(w)\ge 2^{(2h-2)-(h-2)}=2^h=u\ge\delta^*$. In the two exceptional
cases the wrap run is the unique zero run of length $h-1$, so $\CL(w)$ is
attained by the rotation placing this run at the top, namely multiplication
by $2^{m-2}$.

For $(j,a)=\bigl(\frac{u}{2}-3,3\bigr)$ we have $\widetilde{\jmath}=2$ and
$\widetilde{a}=u-4$, hence $w=2\cdot2^h+u-4=3u-4=4\bigl(\frac{3u}{4}-1\bigr)$,
and
\[
2^{m-2}\,w\ =\ 2^{m}\Bigl(\tfrac{3u}{4}-1\Bigr)\ \equiv\ \tfrac{3u}{4}-1
\pmod n .
\]
Every other rotation has at most $h-2$ leading zeros and value at least $u$,
so $\CL(w)=\frac{3u}{4}-1=\delta^*$.

For $(j,a)=\bigl(\frac{u}{2}-4,3\bigr)$ we have $\widetilde{\jmath}=3$ and
$w=3\cdot2^h+u-4=4u-4=4(u-1)$, hence
$2^{m-2}w\equiv u-1\pmod n$, and $\CL(w)=u-1\ge\delta^*$.

Finally, the excluded case $(j,a)=(0,0)$ is the zero residue, which lies in
$T(C_\delta^\perp)$ for every $\delta$, so \eqref{eq:heads7} follows from
\eqref{eq:cl}.
\end{proof}

\begin{remark}[tightness of the club]\label{rem:tight}
The next shift index already fails: for $j=\frac{u}{2}-2$ and $a=3$ one has
$\widetilde{\jmath}=1$, the wrap run has length $h$, and
$w=2^h+u-4=2u-4$ satisfies $2^{m-2}w\equiv\frac{u}{2}-1\pmod n$, so
$\CL(w)\le\frac{u}{2}-1<\delta^*$ and the element
$\bigl(\frac{u}{2}-2\bigr)u+3$ does not lie in $T(C_{\delta^*}^\perp)$. Thus
$j\le\frac{u}{2}-3$ in \eqref{eq:J} is best possible for head intervals of
length $7$ at designed distance $\delta^*$, and Lemma~\ref{lem:heads} cannot
be sharpened within this family.
\end{remark}

\subsection{Proof of Theorem~\ref{thm:main}}

\begin{proof}[Proof of Theorem~\ref{thm:main}]
Let $\delta^*=3u/4-1$. For $m\ge7$ we have $\delta^*=u-4s-1$ with
$s=u/16$, and $u/16\le u/8-1=2^{(m-5)/2}-1$ since $u\ge16$; hence $\delta^*$
is admissible in Theorem~\ref{thm:wszd}, and $C_{\delta^*}$ is
dual-containing. Lemma~\ref{lem:heads} establishes \eqref{eq:heads7} at
$\delta=\delta^*$, so Lemma~\ref{lem:cert} gives
$d(C_{\delta^*}^\perp)\ge\frac{3u}{2}-1$. The Plotkin sum
\cite{Plo60,Ste96} applied to $C_{\delta^*}$ yields a self-dual binary cyclic
code of length $2n$, dimension $n$ and minimum distance
\[
\min\bigl\{2d(C_{\delta^*}),\ d(C_{\delta^*}^\perp)\bigr\}
\ \ge\ \min\Bigl\{2\delta^*,\ \frac{3u}{2}-1\Bigr\}
\ =\ \frac{3u}{2}-2,
\]
using the BCH bound $d(C_{\delta^*})\ge\delta^*$. For $m=5$, $u=8$,
$\delta^*=5$ lies in the admissible window $(u-5,u-1]$, and
$d(C_5^\perp)=12\ge\frac{3u}{2}-1=11$ is known exactly
\cite[Table~III]{HZZ26}; the Plotkin sum gives $[62,31,\ge10]$.
\end{proof}

\begin{table}[!t]
\centering
\caption{Parameters of the Roos club in Theorem~\ref{thm:main} for the first
lengths: $s_1=4$ and
$J=[0,\frac{u}{2}-3]\cup[\frac{u}{2},u-3]\cup[u,\frac{3u}{2}-3]$ in every
row. The last column is the resulting dual distance bound.}
\label{tab:cert}
\renewcommand{\arraystretch}{1.15}
\begin{tabular}{ccccc}
\toprule
$m$ & $u$ & $\delta^*$ & $s_2=|J|-1$ & $d(C_{\delta^*}^\perp)\ge$\\
\midrule
7  & 16  & 11  & 17  & 23\\
9  & 32  & 23  & 41  & 47\\
11 & 64  & 47  & 89  & 95\\
13 & 128 & 95  & 185 & 191\\
15 & 256 & 191 & 377 & 383\\
17 & 512 & 383 & 761 & 767\\
\bottomrule
\end{tabular}
\end{table}

\begin{table}[!t]
\centering
\caption{Resulting self-dual codes $[2n,n,d]$, compared with the best
parameters of \cite[Thm.~39]{WSZCD26} at the same length.}
\label{tab:compare}
\renewcommand{\arraystretch}{1.15}
\begin{tabular}{cccccc}
\toprule
$m$ & $n$ & $u$ & $d$ (Thm.~\ref{thm:main}) & $d$ \cite{WSZCD26} & ratio\\
\midrule
5  & 62     & 8   & 10  & 8   & 1.25\\
7  & 254    & 16  & 22  & 18  & 1.22\\
9  & 1022   & 32  & 46  & 36  & 1.28\\
11 & 4094   & 64  & 94  & 70  & 1.34\\
13 & 16382  & 128 & 190 & 142 & 1.34\\
15 & 65534  & 256 & 382 & 284 & 1.35\\
17 & 262142 & 512 & 766 & 568 & 1.35\\
\bottomrule
\end{tabular}
\end{table}

The head condition of Lemma~\ref{lem:heads} is much weaker than what the
block structure actually provides: for shift indices $j\le u/4-1$,
Lemma~\ref{lem:half} gives heads of length $u/2-1$, and
Conjecture~\ref{conj:blocks} predicts heads of length
$u/2^{t'(j)+1}-1$ beyond that range. Only the last few indices before
$u/2$ have short heads, and Remark~\ref{rem:tight} shows that the very last
surviving index contributes exactly the tight coset leader $\delta^*$. In this
sense the Roos club \eqref{eq:J} extracts precisely as much as head intervals
of uniform length can give at $\delta^*$.

\section{Concluding Remarks}\label{sec:concl}

\subsection{A caveat on shifting variants of the Roos bound}

Motivated by the same construction, \cite{HZZ26} states a variant of the Roos
bound in which the second interval $J$ is allowed to shift with the first
index. That variant is not valid in general: for $m=5$ and $\delta=2$, the
dual $C_2^\perp$ is the $[31,5,16]$ simplex code, while the shifted criterion
applied with $a=0$, $b=8$, $s=1$ would certify $d\ge17$. For this reason we
deliberately used the Roos bound only in its classical fixed-shift form
\eqref{eq:roos}; all our certificates were additionally validated against the
exact distances for $m=5$.

\subsection{How much room is left}

The companion work \cite{He26} shows that for this family the BCH part of the
Plotkin distance is capped: any self-dual code from the Plotkin construction
whose building-block distance is BCH-certified satisfies
$d\le 2u-2$. Theorem~\ref{thm:main} reaches $\frac34$ of that cap. Closing
the remaining gap requires either head intervals longer than seven points at
shift indices beyond $u/2$ (where no full block survives), or a new argument
bounding $d(C_\delta^\perp)$ directly.

\subsection{Summary of the new structural facts}

The analysis of this paper rests on four ingredients that may be useful
independently: the corrected coset-leader formulas
$\CL=u-4l-1$ (F2) and $\CL=u-2l-1$ (F1) with the resulting tightness of the
range $l\le s$ (Section~\ref{sec:even}); the half-block lemma and the
odd-shift critical value $u-4l-3$, which double the number of usable blocks
(Section~\ref{sec:odd}); the collapse $j,\,j+\frac{u}{2},\,j+u\mapsto ju$
inside the Roos club, which turns block heads into a distance certificate of
size $\frac{3u}{2}-1$ (Section~\ref{sec:cert}); and the head condition of
Lemma~\ref{lem:heads}, proved in closed form and tight at the last surviving
shift index. Proving Conjecture~\ref{conj:blocks}, which describes the full
block structure beyond the head intervals, would likely be the first step
towards the cap $2u-2$.

\end{document}